# Detonation Modeling of High-Energy Materials: Integration of Experimental Data, Quantum-Chemical Calculations, and Neural Networks

Ouyang Dihua[a], Darya Anufrieva[b], Victor Abrukov[b], Sergey V. Levchenko[c], Daniil Saperov[b], Sergey Kuzmin[b], Radion Zaripov[c]

[a]*Nanjing University of Science and Technology, Nanjing, Jiangsu Province, China, 210094*

[b]*I.N. Ulianov Chuvash State University, Cheboksary 428015, Russia*

[c]*Skolkovo Institute of Science and Technology, Skolkovo, Moscow 121205, Russia*

Corresponding authors: oydh2020@njust.edu.cn (Ouyang Dihua), abrukov@yandex.ru (V. Abrukov)

## ABSTRACT

A novel approach to the construction of neural network-based multifactor computational models (NN-MCM) is presented for calculating and predicting the detonation velocity of high-energy materials (HEMs) using experimental data and quantum-chemical molecular descriptors (direct problem), as well as for predicting molecular structures that yield a specified detonation velocity (inverse problem). A method of neural network successive approximations (NNSA) is proposed that mitigates random errors in experimental data and improves the quality of NN-MCM. The significance of various molecular descriptors in building NN-MCM is analyzed. The models are constructed using a dataset of 107 experimental detonation velocity measurements for 41 high-energy compounds, with detonation velocities ranging from 1.5 to 9.1 km/s. The results show that the NNSA method significantly reduces the calculation and prediction error compared to a single neural network, and for inverse problems it enables the determination of structural descriptors corresponding to a specified detonation velocity. This work is primarily methodological in nature.

## 1. Introduction

A key challenge in the development and application of high-energy materials (HEMs) is the accurate assessment of their detonation characteristics (detonation velocity and pressure) and safety parameters, including sensitivity to external stimuli such as impact, friction, and heating. Traditional experimental methods for determining these characteristics are expensive, labor-intensive, and hazardous, which stimulates the use of computer modeling, quantum-chemical calculations, and neural networks.

In recent years, machine learning methods have been increasingly used to predict the properties of energetic materials [1–6].

In [1], a convolutional neural network trained on 20,000 potentially energetic molecules predicted key properties, including dipole moment, total electron energy, Chapman-Jouguet (CH) detonation velocity, CH pressure, CH temperature, crystal density, HOMO-LUMO energy gap, and heat of formation.

The deep learning models were created [2] that showed prediction errors within 10% for detonation pressure and 3% for detonation velocity.

In [3], parsimonious neural networks based on open-source data were used to develop interpretable models of HEM’s specific impulse and detonation velocity and pressure of explosives.

A database of 21,000 synthesized molecules with energetic functional groups was compiled in [4]. By combining experimental density measurements with high-throughput electronic structure calculations and atomistic simulations, detonation velocities and pressures were calculated for all compounds. Machine learning models were then trained to predict detonation density, velocity, and detonation pressure.

In [5] examines the relationship between traditional empirical formulas and machine learning by evaluating how structural descriptors and quantum chemical parameters determine the characteristics of explosives. It is emphasized that, while empirical formulas provide rapid application for standard CHNO structures, their accuracy decreases for complex, heterogeneous structures. Machine learning models significantly outperform traditional methods in these cases.

An artificial neural network for predicting the parameters of the Jones-Wilkins-Lee (JWL) equation of state for ideal detonation of explosives using chemical composition, charge density, and enthalpy of formation as input was presented in [6]. Trained on 66 publicly available samples, the model yielded JWL coefficients that closely matched isentropic expansion curves from the literature and theory for HMX, LX-19, and PBX9701.

In the authors’ previous works [7-9], the potential of using effortless feed-forward neural networks (NN) to construct multifactor computational models (MCMs) that solve both the direct and inverse detonation problems for HEMs was demonstrated. However, the approaches used in those studies relied on simple sets of descriptors and did not address the problem of random errors in experimental data.

In contrast to [6–8], this work presents NN-MCMs built using a new set of descriptors obtained from quantum-chemical calculations that describe the energetic, structural, and electronic properties of HEM molecules.

Another key methodological novelty is the application of the authors’ method of neural network successive approximations (NNSA) [10,11] to level out random errors in experimental data and obtain highly smooth functional dependencies. This approach significantly improves the quality of the models.

The main novel contributions of this study are:

1. The introduction of the NNSA method based on simple feed forward neural networks into the field of HEM detonation modeling;

2. The creation of NN-MCMs that solve direct and inverse problems using a various set of quantum-chemical descriptors, a small dataset size, and simple feed forward neural networks;

3. A demonstration of the potential of the NNSA method for molecular design tasks.

## 2. Methodology

### *2.1. Dataset Description*

The dataset used in this work comprises 107 experimental detonation velocity measurements for 41 high-energy compounds. These include HEMs such as TNT, RDX, HMX, PETN, and DATB. Experimental detonation velocities (VOD) range from 1.5 to 9.1 km/s, and the actual charge densities ($\rho$) range from 0.25 to 1.9 $g/cm^3$. The dataset was compiled from open literature sources [12–17] and represents diverse molecular structures, providing a sufficient basis for model training and validation.

It is important to acknowledge that the dataset size (107 experimental points for 41 compounds) is relatively modest by modern machine learning standards. However, this limitation is deliberate and methodological in nature. First, the compilation focused exclusively on high-quality experimental data obtained from well-documented sources, prioritizing accuracy over quantity to ensure the reliability of the reference dataset. Second, the proposed NNSA method, combined with early stopping, is specifically designed to mitigate the risk of overfitting when working with limited experimental data. Furthermore, the use of a fixed test set (20% holdout) is supplemented by reporting training and test performance metrics (MSE and $R^2$) for both NN1 and NN2, providing transparent quantitative evidence of generalization capability rather than mere memorization.

### *2.2. Calculation of Quantum-Chemical Descriptors*

Quantum-chemical calculations were performed using the ORCA package [18] within density functional theory (DFT) using the composite r2SCAN-3c method [19], which combines a modified triple-zeta basis set with the D4 dispersion correction, to optimize the structure of each molecule and calculate metadata.

For the obtained equilibrium geometries, atomization and formation energies were computed at the B3LYP/cc-pVTZ level with basis set superposition error (BSSE) correction.

For the optimized equilibrium structures, a set of descriptors was evaluated, including:

- homo: energy of the highest occupied molecular orbital, approximately equal (with opposite sign) to the ionization potential, eV;

- homo_lumo: energy gap between the lowest unoccupied molecular orbital and the highest occupied molecular orbital, eV;

- dp_abs: magnitude of the molecular dipole moment, Debye (D);

- rc_min_max: ratio of the minimum rotational constant to the maximum rotational constant, dimensionless;

- mol_size: molecular size defined as the distance between the two most distant atoms in the molecule, Å;

- C_C, C_Cl, C_F, C_H, C_N, C_O, H_N, H_O, N_F, N_N, N_O, O_Cl, O_O: total bond orders between the corresponding atom types in the molecule, dimensionless, estimated using Mulliken population analysis based on electron density;

- at_en: atomization energy of the molecule, eV;

- form_en: formation energy of the molecule relative to graphite, $CO_2$, and gaseous $H_2O$, eV.

### *2.3. Preliminary Ranking of Quantum-Chemical Descriptors*

When constructing NN-MCMs to predict detonation velocity (VOD) from the molecular structure and composition of HEMs, primary attention should be given to descriptors directly related to the fundamental factors determining VOD.

According to classical Chapman–Jouguet theory and its modern generalizations (Zel’dovich–von Neumann–Döring models, multiphase and heterogeneous models), VOD is determined by:

1. Heat of explosion Q – the amount of energy released upon decomposition of the explosive and subsequent recombination of products into stable compounds ($CO_2$, $H_2O$, $N_2$, etc.);

2. Density $\rho$ – the bulk density of the actual explosive charge achieved during manufacturing. Higher density means more energetic material per unit volume, leading to higher pressure and temperature in the reaction zone;

3. Equation of state (P–V–T relationship) of the detonation products, which determines the conversion of thermal energy into pressure and directly depends on the stoichiometry and composition of the products.

Considering these three factors, the ranking of descriptors (metadata describing the energetic, structural, and electronic properties of HEM molecules) can be formulated as follows:

- Most significant descriptors: Energetic characteristics (form_en, at_en), which are directly linked to Q via Hess’s law.

- Second in significance: Structural and morphological descriptors (rc_min_max, mol_size, dp_abs), acting as predictors of density $\rho_0$ through molecular packing efficiency.

- Third in significance: Electronic structure descriptors (total bond orders), which provide detailed information on elemental composition and connectivity, allowing the model to predict the stoichiometry of detonation products.

Descriptors related to electronic structure (homo, homo_lumo) are important for assessing kinetic stability and reactivity, but they have a weaker influence on VOD modeling compared to energetic and density descriptors, since fine details of reaction pathways during detonation are less critical for this task.

### *2.4. Neural Network Modeling*

The authors’ NNSA method was used to construct the neural network models.

The NNSA method involves a two-stage training process. The first neural network (NN1) is trained on the original dataset. This network is intentionally made “weak” with a minimal number of neurons in the hidden layer (two) to avoid overfitting and capture only the dominant trend in the data. The second neural network (NN2) is trained on the outputs of NN1. Training on the smoothed predictions of NN1, rather than on the original experimental data, allows NN2 to build a highly smooth functional dependency, effectively mitigating random experimental errors in detonation velocity or density measurements. This process can be viewed as a simulation of an “ideal experiment” free from random errors.

## 3. Results and Discussion

This section presents the main results of applying the proposed methodology for constructing NN-MCMs to solve the direct and inverse detonation problems for HEMs.

### *3.1. Data Analysis*

The original dataset used to build the NN-MCMs includes experimental characteristics (detonation velocity VOD and actual charge density ρ), tabulated values (molar enthalpy of formation delHf), and quantum-chemical descriptors (e.g., molecular formation energy form_en, etc.). This combination of empirical and theoretical information serves as the basis for constructing models that link microscopic molecular properties to the macroscopic characteristic – detonation velocity VOD.

Sample data for a subset of the 41 compounds are given in Table 1.

Table 1. Sample data for a subset of the 41 compounds.

| Name | Phys. state | C | H | N | O | Rho, gm/cc | delHf, kcal/mol | VOD, km/s | C_C | … | O_O | form_en, eV | … |
|---|---|---|---|---|---|---|---|---|---|---|---|---|---|
| ABH | solid | 24 | 6 | 14 | 24 | 1.78 | 116.0 | 7.6 | 29 | … | 3 | 72.4 | … |
| ABH | solid | 24 | 6 | 14 | 24 | 1.64 | 116.0 | 7.2 | 29 | … | 3 | 72.4 | … |
| AN | solid | 0 | 4 | 2 | 3 | 1.30 | -87.3 | 5.27 | 0 | … | 0 | 3.4 | … |
| AN | solid | 0 | 4 | 2 | 3 | 0.82 | -87.3 | 3.49 | 0 | … | 0 | 3.4 | … |
| AN | solid | 0 | 4 | 2 | 3 | 0.70 | -87.3 | 1.5 | 0 | … | 0 | 3.4 | … |
| BTF | solid | 6 | 0 | 6 | 6 | 1.86 | 144.6 | 8.49 | 7 | … | 1 | 22.3 | … |
| BTF | solid | 6 | 0 | 6 | 6 | 1.76 | 144.6 | 8.26 | 7 | … | 1 | 22.3 | … |
| CTA | solid | 3 | 0 | 12 | 0 | 1.15 | 219.0 | 5.6 | 0 | … | 0 | 13.5 | … |
| CTA | solid | 3 | 0 | 12 | 0 | 1.02 | 219.0 | 5.5 | 0 | … | 0 | 13.5 | … |
| DATB | solid | 6 | 5 | 5 | 6 | 1.79 | -23.6 | 7.52 | 7 | … | 1 | 16.9 | … |
| DATB | solid | 6 | 5 | 5 | 6 | 1.65 | -23.6 | 7.5 | 7 | … | 1 | 16.9 | … |
| DATB | solid | 6 | 5 | 5 | 6 | 1.43 | -23.6 | 6.6 | 7 | … | 1 | 16.9 | … |
| DATB | solid | 6 | 5 | 5 | 6 | 1.38 | -23.6 | 6.47 | 7 | … | 1 | 16.9 | … |
| DATB | solid | 6 | 5 | 5 | 6 | 1.21 | -23.6 | 5.88 | 7 | … | 1 | 16.9 | … |
| DATB | solid | 6 | 5 | 5 | 6 | 1.80 | -23.6 | 7.6 | 7 | … | 1 | 16.9 | … |
| DEGN | liquid | 4 | 8 | 2 | 7 | 1.38 | -99.4 | 6.76 | 2 | … | 1 | 13.8 | … |
| DINA | solid | 4 | 8 | 4 | 8 | 1.67 | -65.9 | 8 | 2 | … | 1 | 17.0 | … |
| DINA | solid | 4 | 8 | 4 | 8 | 1.60 | -65.9 | 7.72 | 2 | … | 1 | 17.0 | … |
| DINA | solid | 4 | 8 | 4 | 8 | 1.47 | -65.9 | 7.58 | 2 | … | 1 | 17.0 | … |
| … | … | … | … | … | … | … | … | … | … | … | … | … | … |

The Pearson correlation coefficient matrix (Table 2) revealed a strong linear correlation between density ($\rho$) and detonation velocity (VOD), with a coefficient of about 0.9. This result agrees with the well-known trend of increasing VOD with density. However, analysis of the Pearson correlation coefficients for all other factors – all of which are very small – indicates that a linear model based solely on density cannot capture the full complexity of the detonation process. That is, the problem is substantially nonlinear. This directly justifies the use of nonlinear modeling methods, such as neural networks, which are capable of capturing complex nonlinear multifactor relationships.

Table 2. Pearson correlation coefficient matrix

| **Input Fields** | **Correlation with VOD** |
|---|---|
| C | 0.151 |
| H | 0.015 |
| N | 0.236 |
| O | 0.153 |
| **rho** | **0.899** |
| delHf | 0.131 |
| C_C | 0.118 |
| C_H | 0.003 |
| C_N | 0.252 |
| C_O | -0.014 |
| H_N | 0.024 |
| H_O | -0.160 |
| N_N | 0.068 |
| N_O | 0.180 |
| O_O | 0.108 |
| at_en | -0.137 |
| dp_abs | -0.011 |
| form_en | 0.188 |
| homo | 0.166 |
| homo_lumo | -0.317 |
| mol_size | 0.188 |

### *3.2. Direct Problem: Calculation and Prediction of Detonation Velocity (VOD)*

The two-stage NNSA scheme was used.

The first neural network (NN1) is trained directly on the original data, which may contain random measurement errors in VOD and $\rho$. Its structure includes an input layer (factors), a hidden layer with the smallest possible number of neurons (two), and an output layer (target function VOD). Using a “weak” network at the first stage (small number of neurons in the hidden layer) is a critical methodological technique to avoid overfitting.

Evaluation of NN1 quality on the training data gives a mean squared error (MSE) on the order of $5.8 \times 10^{-3}$ $(km/s)^2$, corresponding to a root-mean-square error (RMSE) of about 0.076 km/s. On a separate test set (20% of data not used in training), the RMSE is approximately 0.10 km/s. This indicates that even a simple network, without overfitting, can capture the main trend in the data.

The second neural network (NN2) is trained not on the original data but on the VOD_OUT values predicted by NN1. This network is “stronger”, having four neurons in the hidden layer. The result demonstrates a sharp improvement in model quality on the training data: the MSE decreases by about two orders of magnitude to about $4.2 \times 10^{-5}$ $(km/s)^2$ (RMSE ≈ 0.0065 km/s). However, on the test set the RMSE is about 0.09 km/s, which is comparable to the NN1 performance and remains within typical experimental error (0.1–0.2 km/s).

This result is fundamental. The NNSA method acts as a highly effective means of leveling out random experimental errors.

The substantial reduction in error on the training set, combined with the fact that the error on the test set remains within experimental uncertainty, demonstrates that NN2 has discovered a smoother and more generalized representation of the dependence of VOD on the factors. The first network (NN1) acts as a smoothing operator, extracting the main pattern, while the second network (NN2), trained on the already smoothed data, constructs a smooth functional dependency. Such a procedure can be considered a simulation of an “ideal experiment”, and it confirms that the NNSA method is a good tool for working with experimental data containing random errors.

Figure 1 shows the structure of NN1.

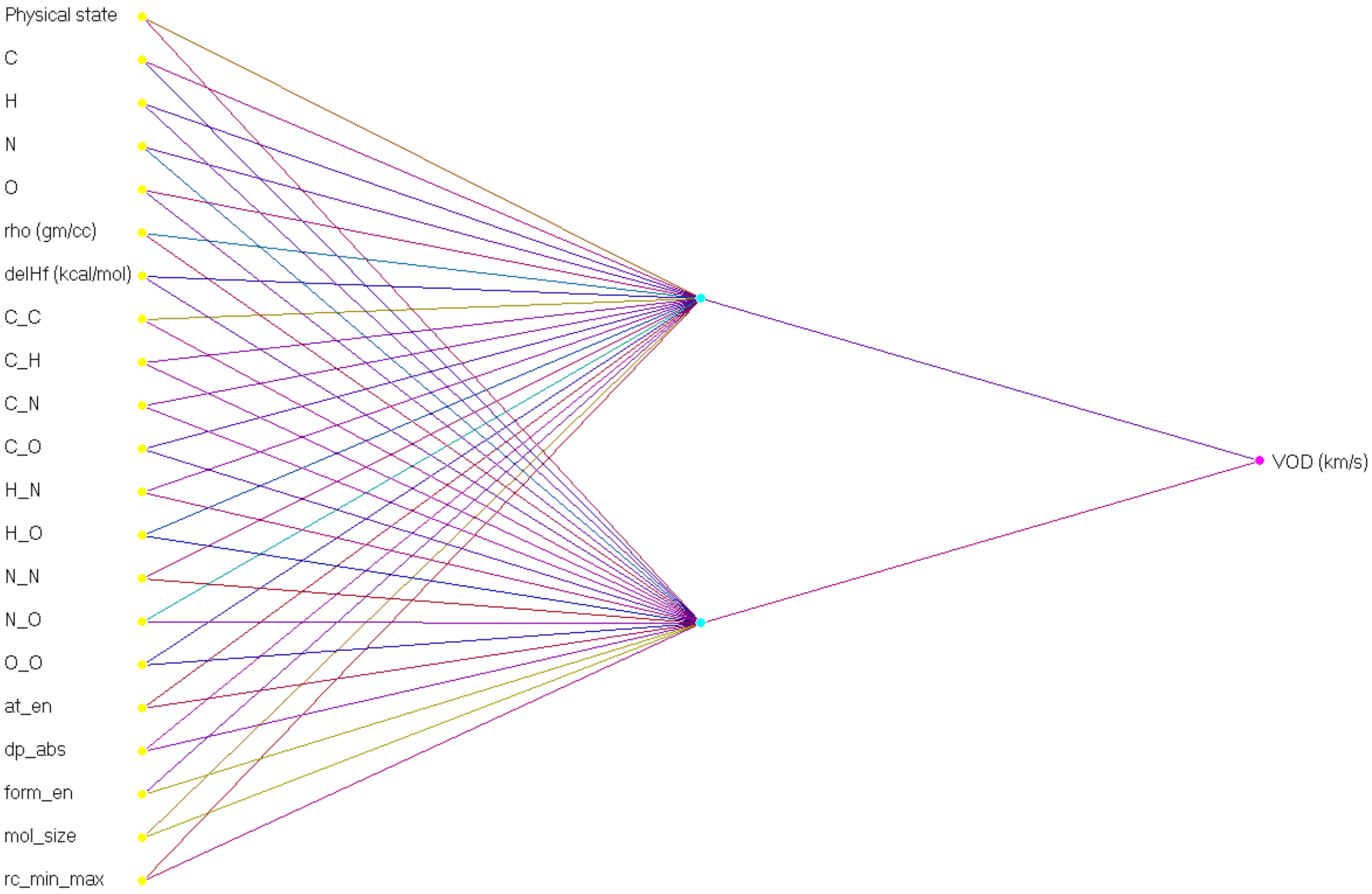

Figure 1: Schematic of NN1 architecture – input layer, one hidden layer with 2 neurons, output layer

The scatter plot for NN1 is shown in Figure 2.

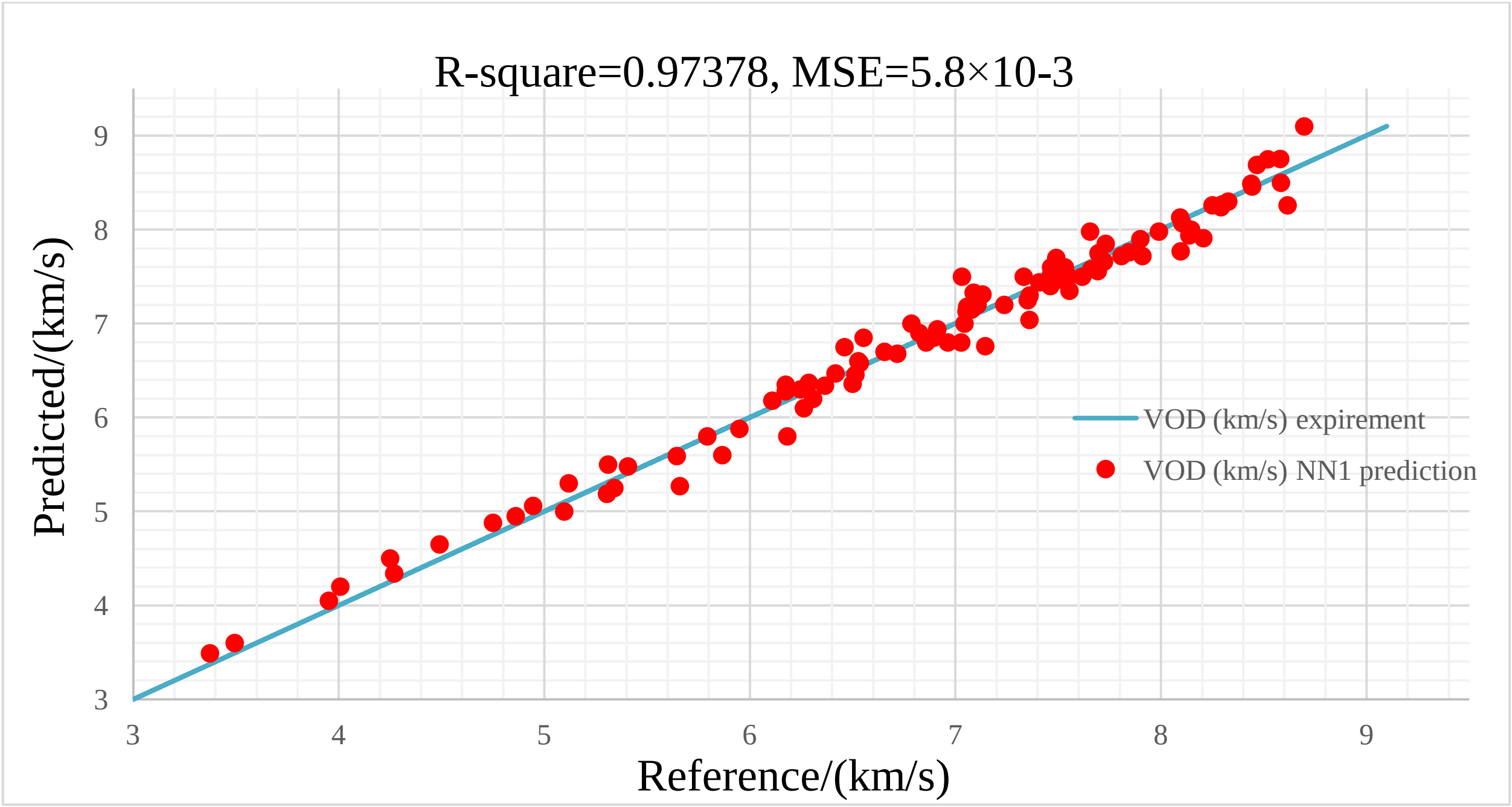

Figure 2: Scatter plot of predicted vs. experimental VOD for NN1, showing reasonable agreement around the diagonal line

Figure 3 shows the structure of NN2.

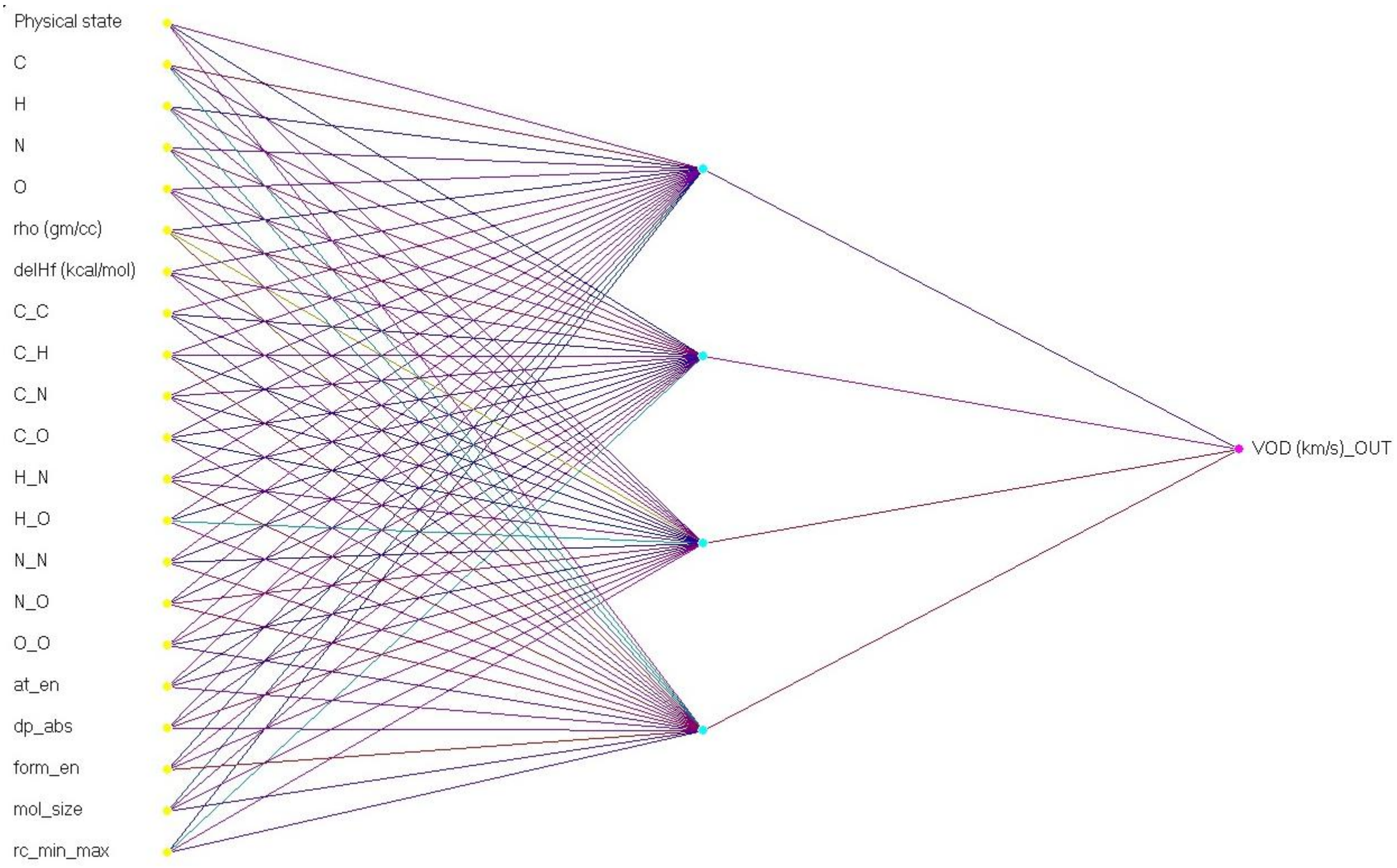

Figure 3: Schematic of NN2 architecture – input layer, one hidden layer with 4 neurons, output layer.

The scatter plot for NN2 is shown in Figure 4.

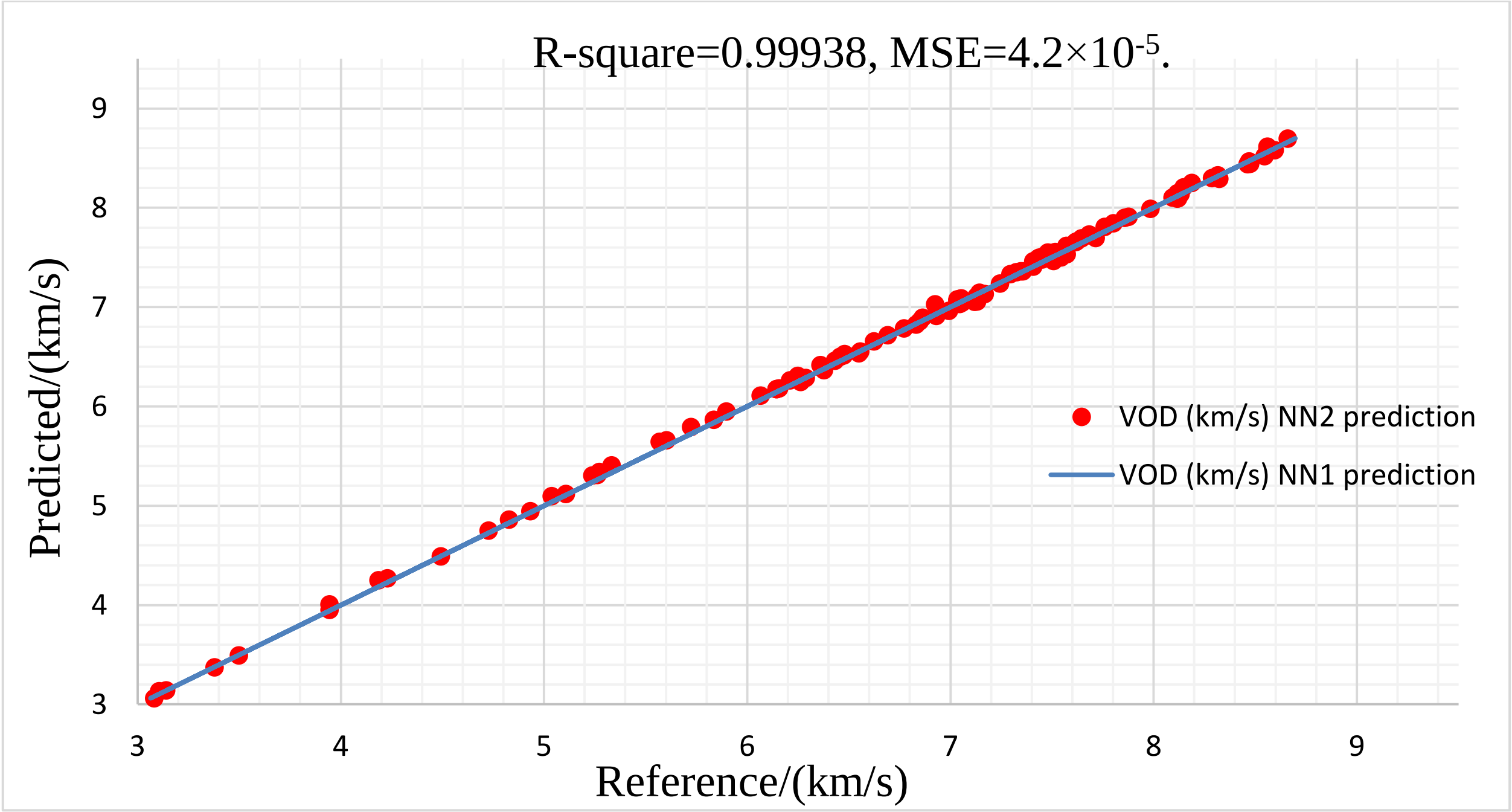

Figure 4: Scatter plot of NN2 predictions vs. NN1 predictions, demonstrating excellent agreement and the final smoothing effect of NNSA

From a methodological point of view, it should be emphasized again that, as a first approximation, one should use a “weak” neural network with the smallest possible number of neurons in the hidden layer (in our case, two) to avoid over fitting.

The trained NN2 represents a computational structure. It can be called a ready-to-use computational tool (a calculator). This calculator incorporates all the relationships between VOD (target function) and the factors identified during NN2 training. It allows VOD to be computed for any set of factor values within the ranges represented in the training data table.

Table 3 presents a representative calculator scheme for the direct problem (using ABH as an example). The calculator allows instant computation of VOD_OUT_OUT for any realistic factor values within the ranges represented in the training data.

Table 3. Calculator scheme (sample input for ABH in Table 1)

| Input Field | Value |
| --- | --- |
| Physicalstate | solid |
| C | 24.00 |
| H | 6.00 |
| N | 14.00 |
| O | 24.00 |
| rho (gm/cc) | 1.78 |
| delHf (kcal/mol) | 116.00 |
| C_C | 2.41 |
| C_H | 5.67 |
| C_N | 11.86 |
| C_O | 2.27 |
| H_N | 0.00 |
| H_O | 0.00 |
| N_N | 1.64 |
| N_O | 44.13 |
| O_O | 3.45 |
| at_en (eV) | -4.63 |
| dp_abs (D) | 1.71 |
| form_en (eV) | 72.42 |
| mol_size (Å) | 1.42 |
| rc_min_max | 0.16 |
| **Output** | |
| **VOD_OUT_OUT(km/s)** | **7.53** |

The plot shown in Figure 5 is physically meaningful and agrees with classical detonation theory: increasing density leads to an increase in VOD.

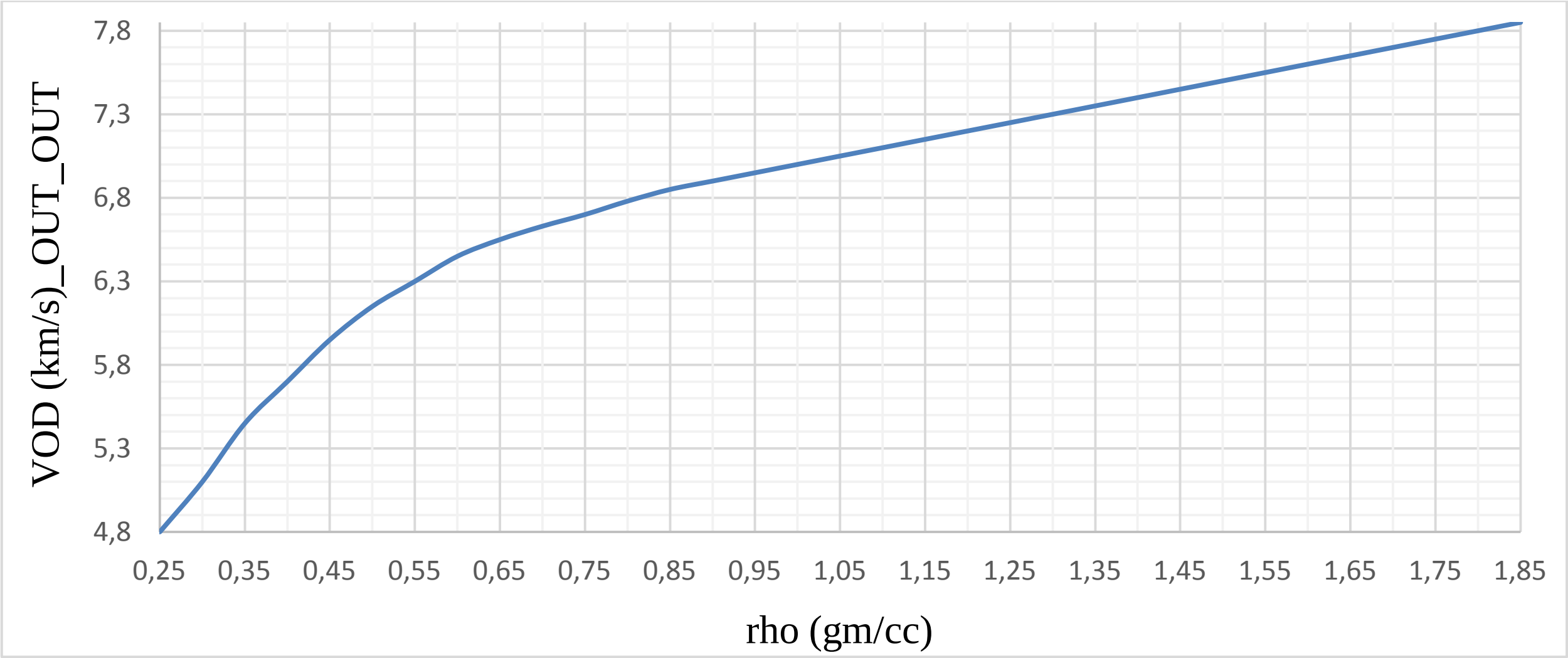

Figure 5: Plot of VOD_OUT_OUT vs. density, showing a monotonically increasing curve

Importantly, the model revealed that for different high-energy compounds, the dependence of VOD_OUT_OUT on density $\rho$ may be different, reflecting the influence of molecular structure on the density–velocity relationship. Figure 6 shows this behavior for another compound.

Figure 6 shows this behavior for another compound, demonstrating that the slope and absolute values of VOD_OUT_OUT vs. density can vary significantly depending on the molecular structure.

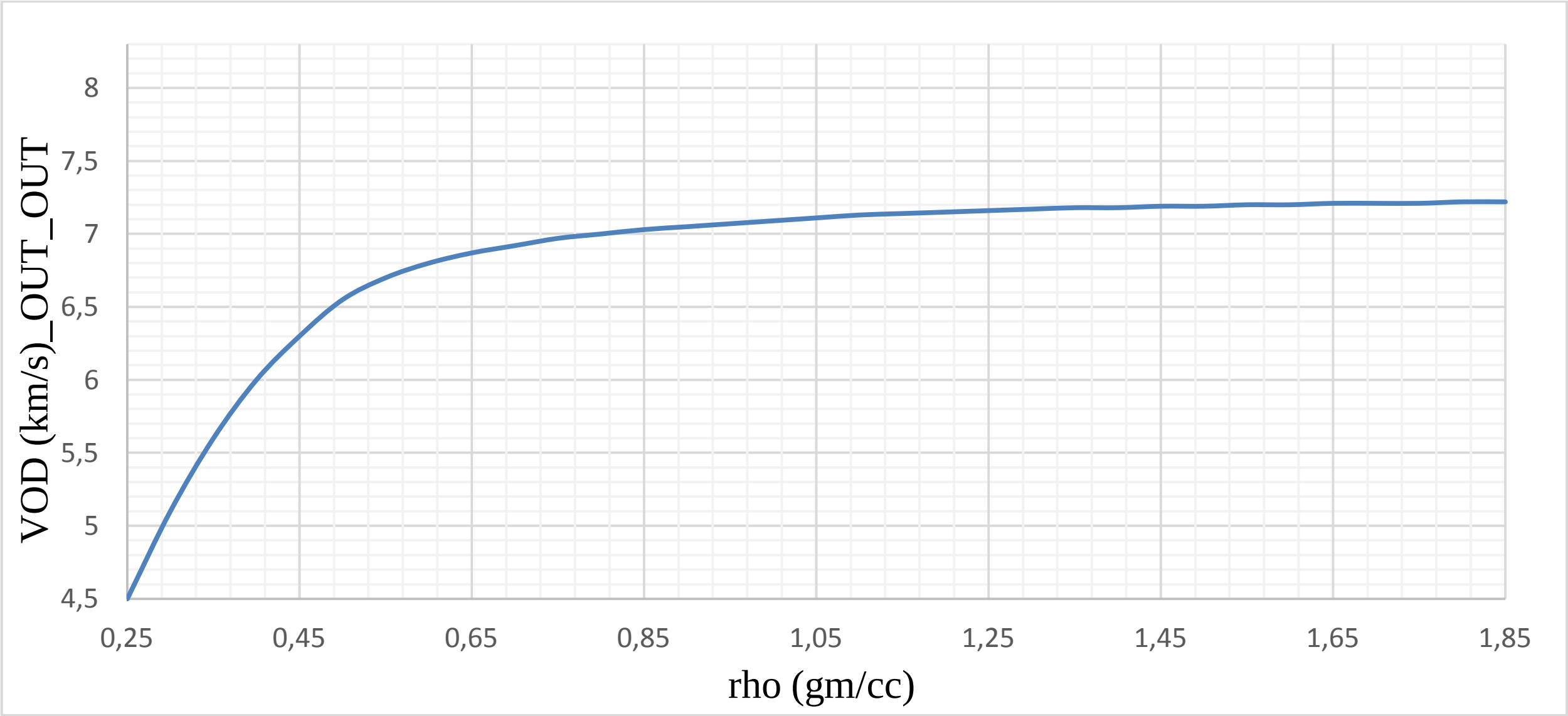

Figure 6: Plot of VOD_OUT_OUT vs. $\rho$ for another compound, showing a different slope compared to Figure 5

Additional calculator examples demonstrating the dependence of VOD on individual molecular descriptors (C_C, O_O, and form_en) are provided in Tables S1–S3 of the Supplementary Information. The corresponding plots are shown in Figures 7–9 below.

Figures 5-9 and Tables 3 and S1–S3 not only fully conform to generally accepted concepts but also demonstrate the functionality of the calculator and the possibility of using it to study new compounds without conducting real experiments.

Figure 7 presents the dependence of VOD_OUT_OUT on the total carbon-carbon bond order (C_C), with all other factors held fixed.

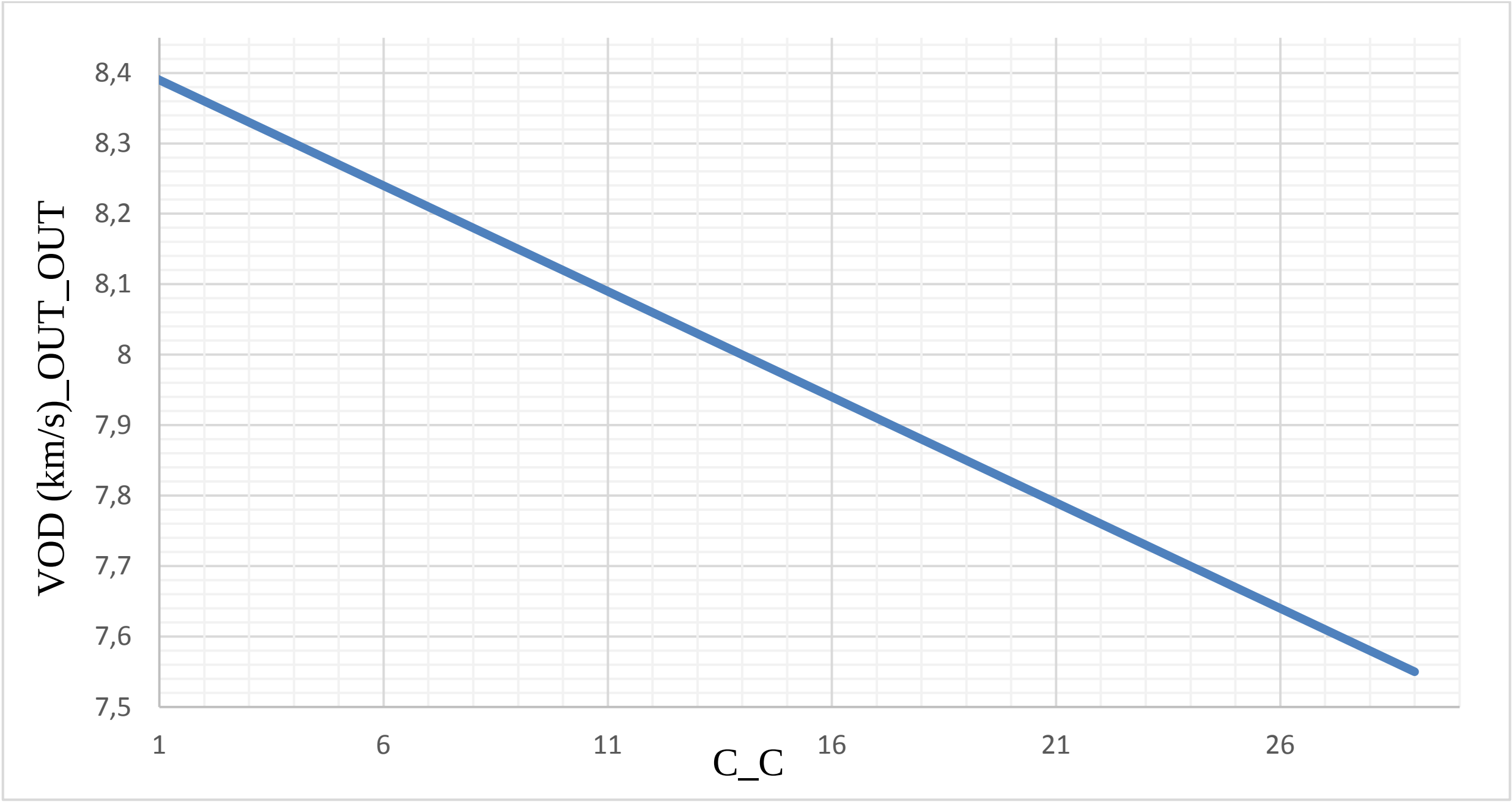

Figure 7: Plot showing VOD_OUT_OUT as a function of C_C bond order, with other factors fixed.

A similar analysis can be performed for the oxygen-oxygen bond order (O_O), as shown in Figure 8. It illustrates the dependence of VOD_OUT_OUT on the total oxygen-oxygen bond order (O_O), using a liquid compound as an example, with all other factors held fixed.

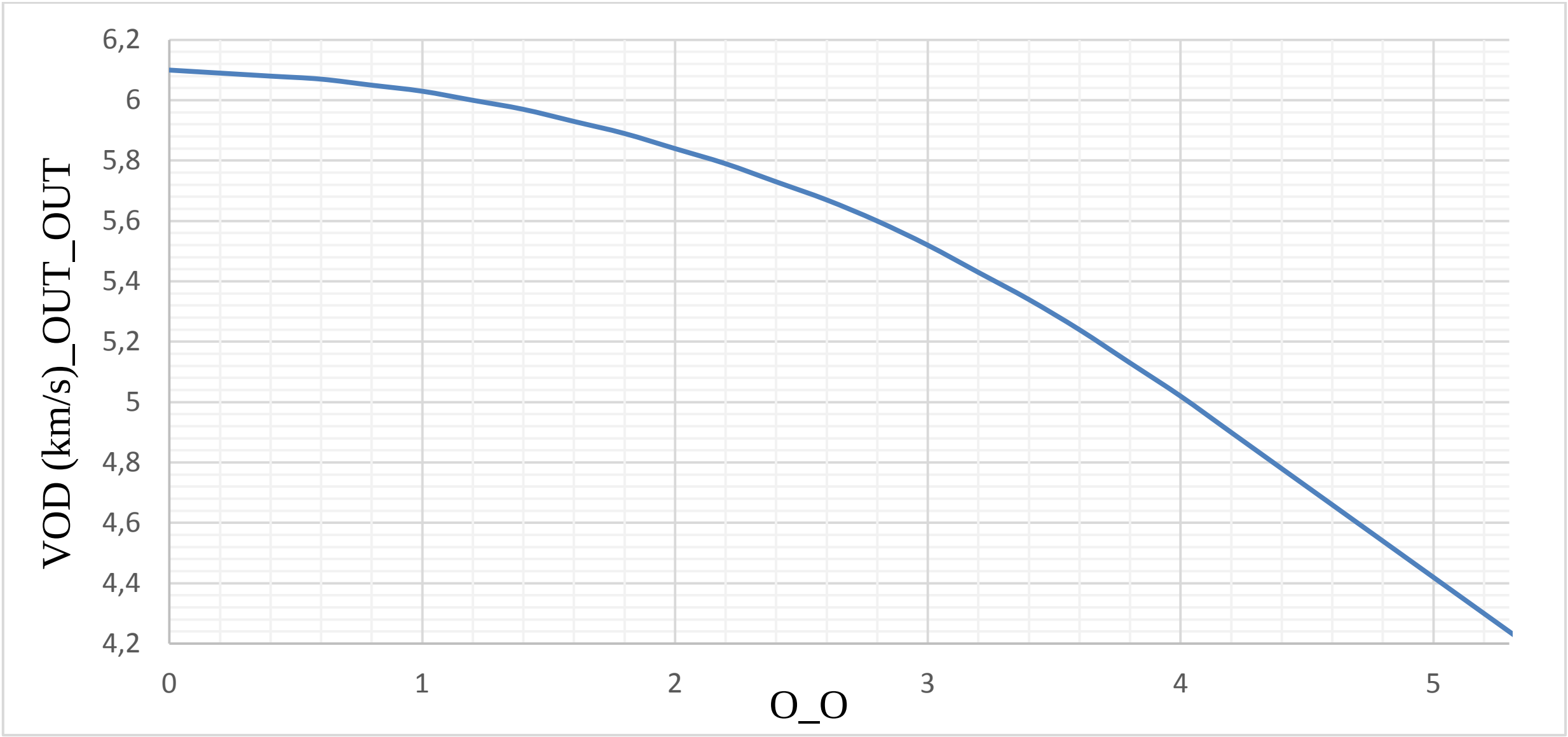

Figure 8: Plot showing VOD as a function of O_O bond order, with other factors fixed.

Finally, the influence of the molecular formation energy (form_en) on detonation velocity is examined in Figure 9.

Figure 9 shows the dependence of VOD_OUT_OUT on the molecular formation energy (form_en), with all other factors held fixed.

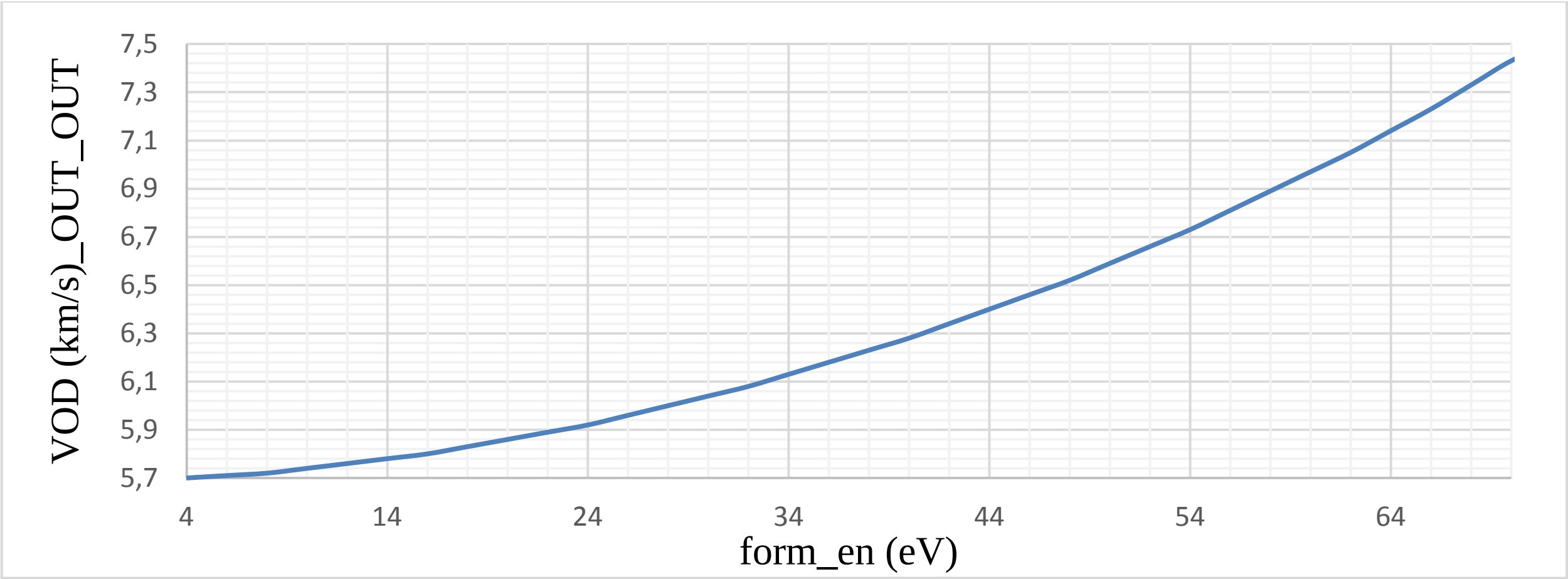

Figure 9: Plot showing VOD as a function of form_en, with other factors fixed]

A crucial methodological note is necessary.

These plots (Figures 7-9) represent one-dimensional "slices" of a multifactor hypersurface. They are conditional in nature because, in reality, a change in one molecular descriptor (e.g., C_C bond order) inevitably entails changes in other related descriptors (energies, size, etc.).

The significance of such plots (Figures 7-9) lies in the following:

1. To assess the trend: determine whether an increase in the descriptor promotes an increase or decrease in VOD (e.g., VOD increases with increasing form_en);

2. To provide model validation: check whether the model predictions look physically plausible (absence of unphysical jumps or asymptotes);

3. To perform a "ceteris paribus" analysis: understand the isolated contribution of a factor in an artificial but controlled scenario.

The limitation is that these plots cannot be used for quantitative determination of VOD under real molecular modifications.

To calculate VOD, NN2 must be used as a calculator, varying the interrelated factors not arbitrarily but based on chemical intuition or additional calculations.

### *3.3. Inverse Problem: Predicting Structure from a Given Property*

The most complex and practically important task is the design of a molecule that provides a required VOD value.

This work presents examples of solving the inverse problem for two structural descriptors: total carbon-carbon bond order (C_C) and total oxygen-oxygen bond order (O_O). The methodology for using NNs is similar to that used for the direct problem.

The inverse neural network NN1 (INN1) is trained to predict C_C and O_O from the original data, including VOD_OUT as a factor. Its structure is shown in Figure 10.

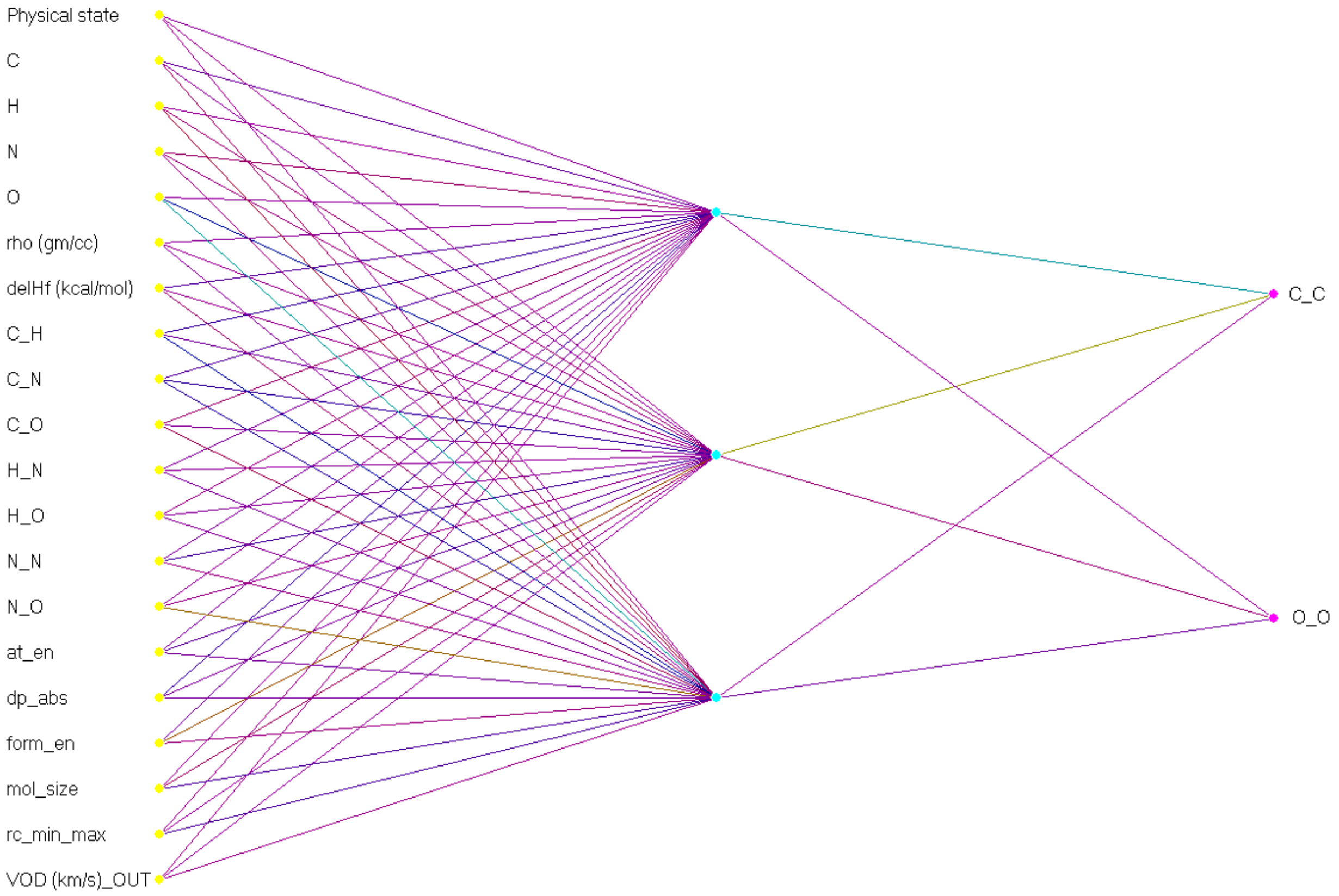

Figure 10: INN1 architecture – input layer, one hidden layer with 3 neurons, output layer for C_C and O_O

Figure 11 presents a scatter plot for C_C_OUT (C_C predicted by INN1).

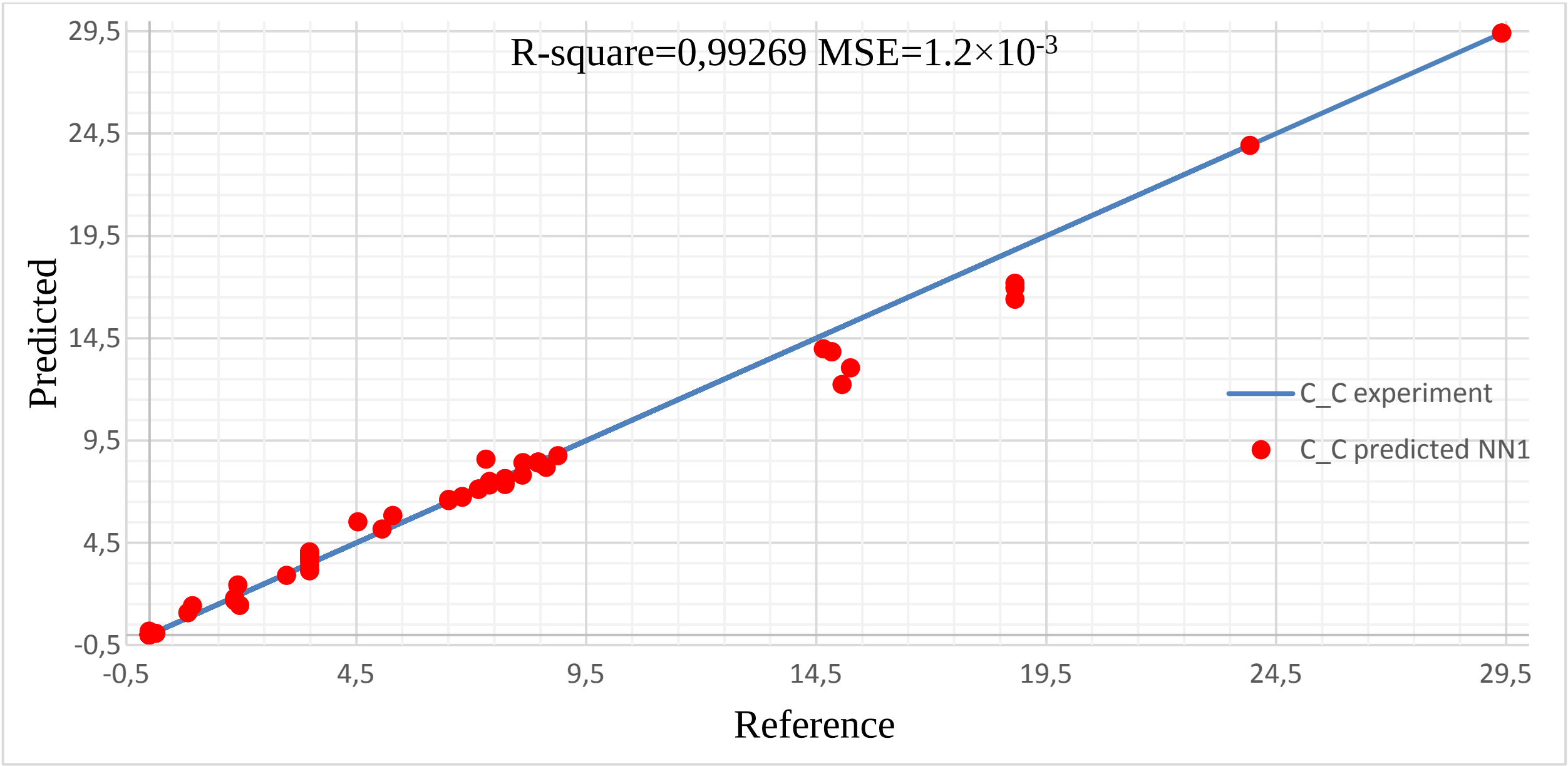

Figure 11: Scatter plot of predicted vs. target C_C for INN1.

The MSE of this model on the training data is larger than in the direct problem, reflecting the increased complexity of the inverse problem.

The inverse neural network NN2 (INN2) is trained on the smoothed outputs of INN1: C_C_OUT and O_O_OUT. Its structure is shown in Figure 12.

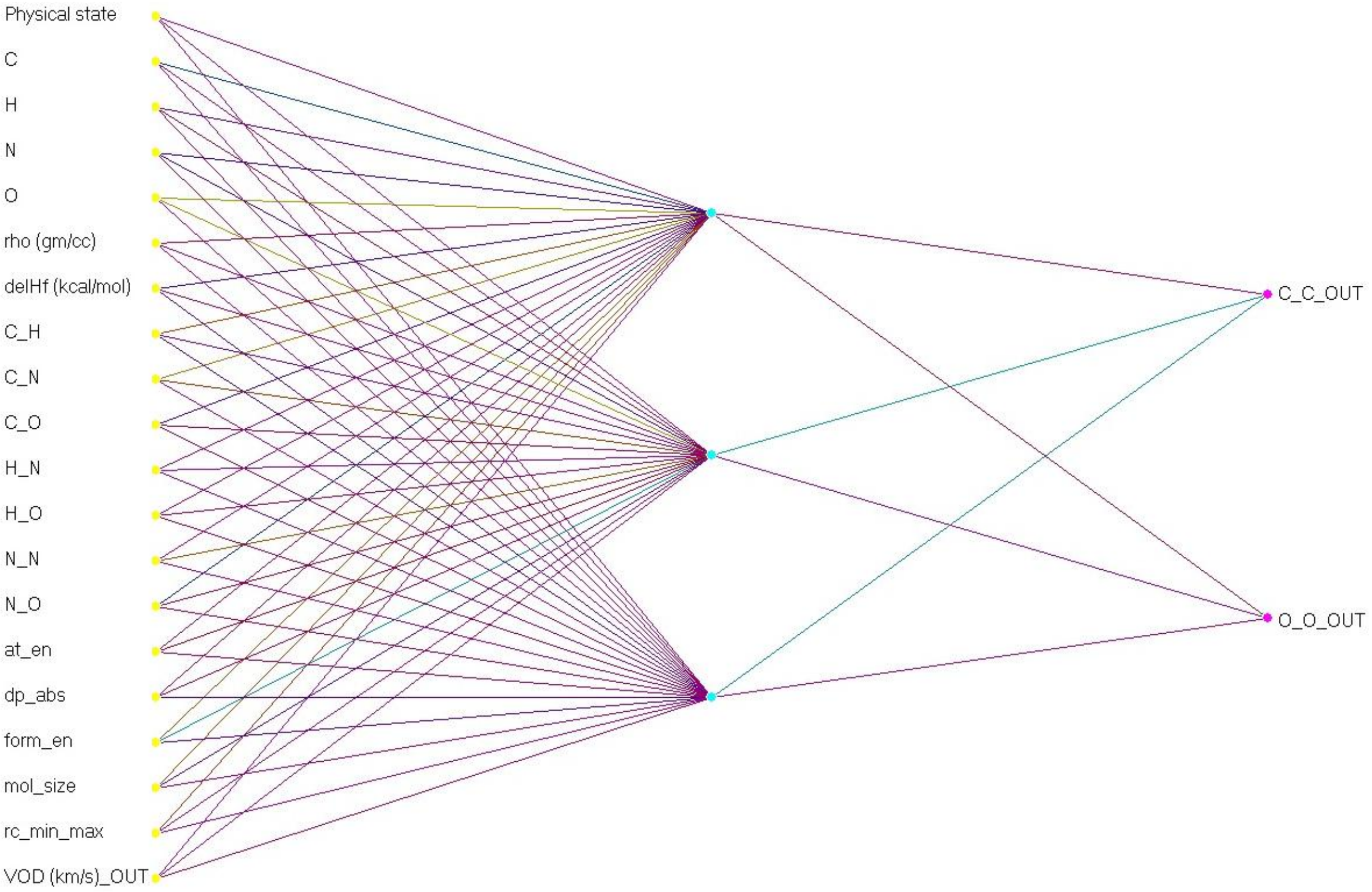

Figure 12: INN2 architecture – input layer, hidden layer with 3 neurons, output layer for C_C_OUT and O_O_OUT.

Figure 13 shows a scatter plot for C_C_OUT_OUT (C_C predicted by INN2).

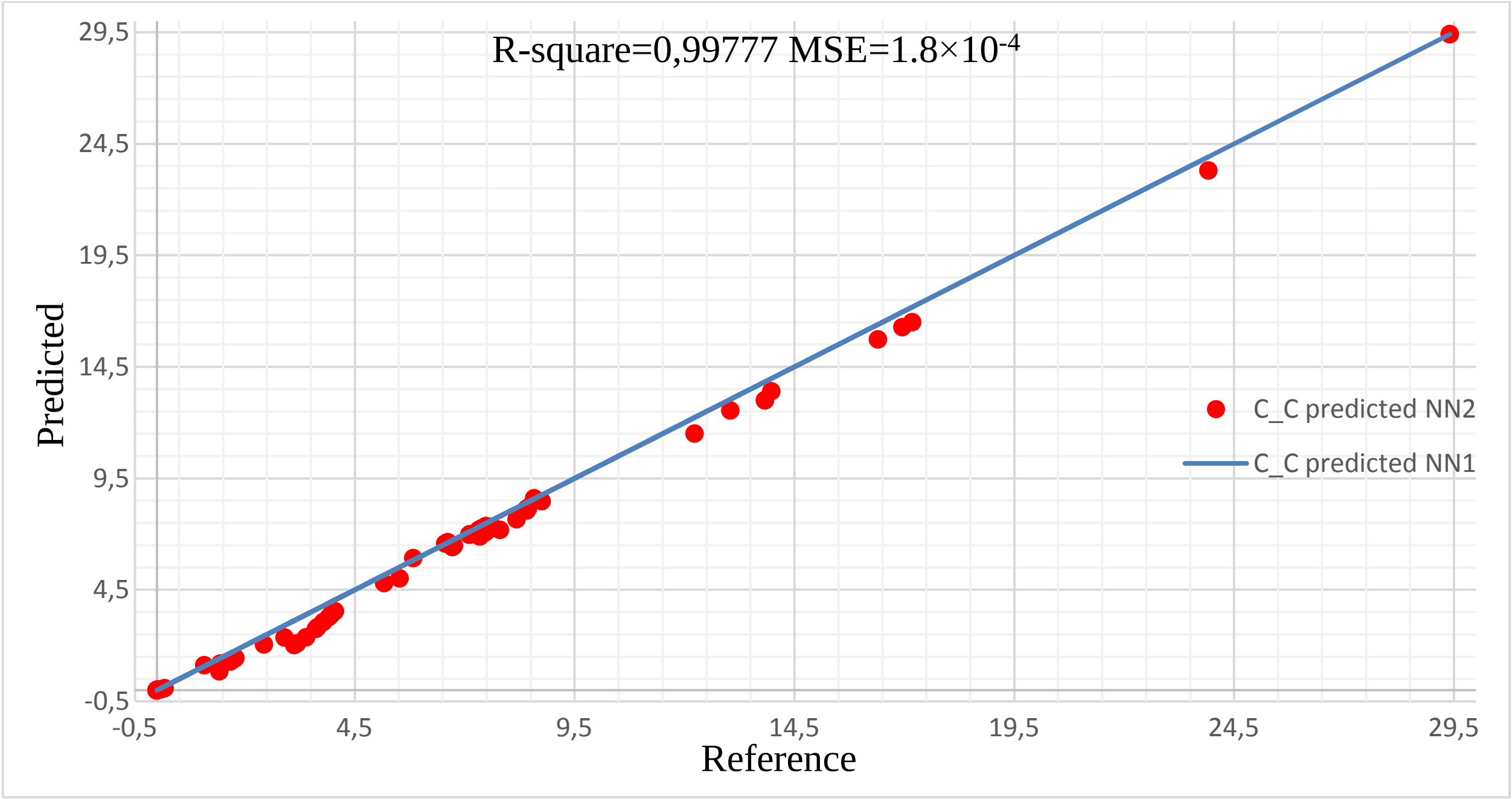

Figure 13: Scatter plot of predicted vs. target C_C for INN2, showing improved agreement.

The result demonstrates a substantial improvement in quality on the training data, confirming that the NNSA method is also effective for solving the inverse problem.

Table 8 presents the calculator scheme for the inverse problem. The calculator allows the user to set a target VOD and instantly compute the required values of C_C and O_O.

Figures 14 and 15 show plots of the relationships between bond orders O_O_OUT_OUT and C_C_OUT_OUT and detonation velocity VOD_OUT. The plots show “trends” linking O_O_OUT_OUT and C_C_OUT_OUT with VOD_OUT. They indicate, for example, that to achieve a higher VOD, according to the NN model, a reduction in C_C and O_O bond orders is required.

These relationships can be useful for a synthetic chemist wondering in which direction to modify a molecule to achieve the desired effect.

Table 8. Calculator scheme for the inverse problem (target VOD = 7.13 km/s)

| **Input Field** | **Value** |
| --- | ---: |
| Physical state | solid |
| C | 12.00 |
| H | 4.00 |
| N | 8.00 |
| O | 12.00 |
| rho (gm/cc) | 1.60 |
| delHf (kcal/mol) | 67.90 |
| C_H | 3.75 |
| C_N | 7.36 |
| C_O | 0.48 |
| H_N | 0.00 |
| H_O | 0.00 |
| N_N | 2.03 |
| N_O | 20.13 |
| at_en (eV) | -4.50 |
| dp_abs (D) | 1.75 |
| form_en (eV) | 39.61 |
| mol_size (Å) | 13.36 |
| rc_min_max | 0.27 |
| **VOD (km/s)** | **7.13** |
| **Output Field** | |
| **C_C_OUT_OUT** | **12.54** |
| **O_O_OUT_OUT** | **2.47** |

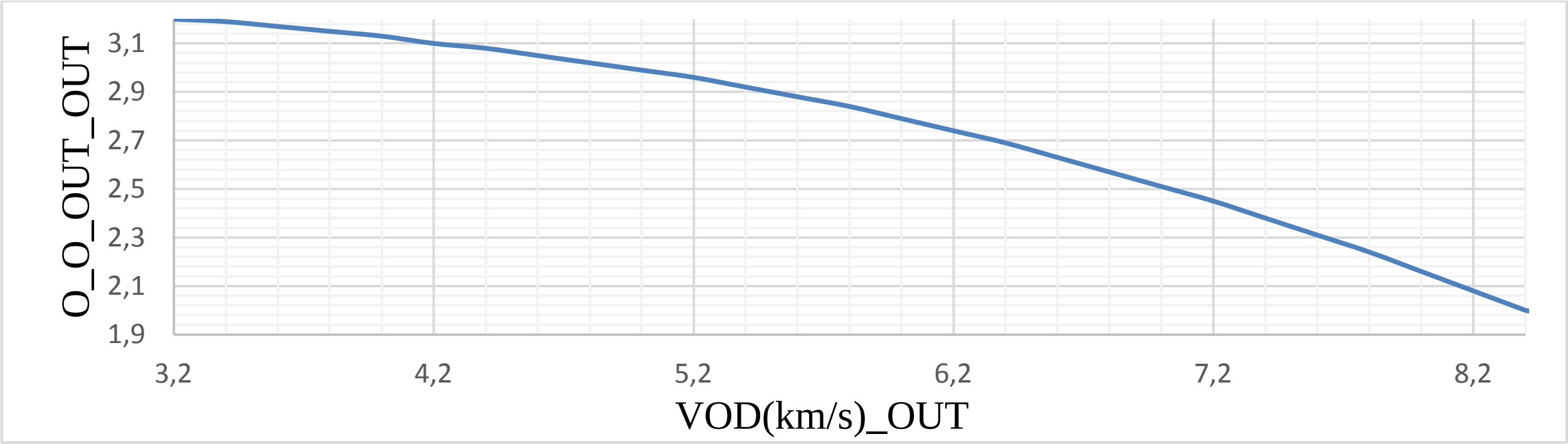

Figure 14: Plot showing O_O bond order decreasing with increasing VOD

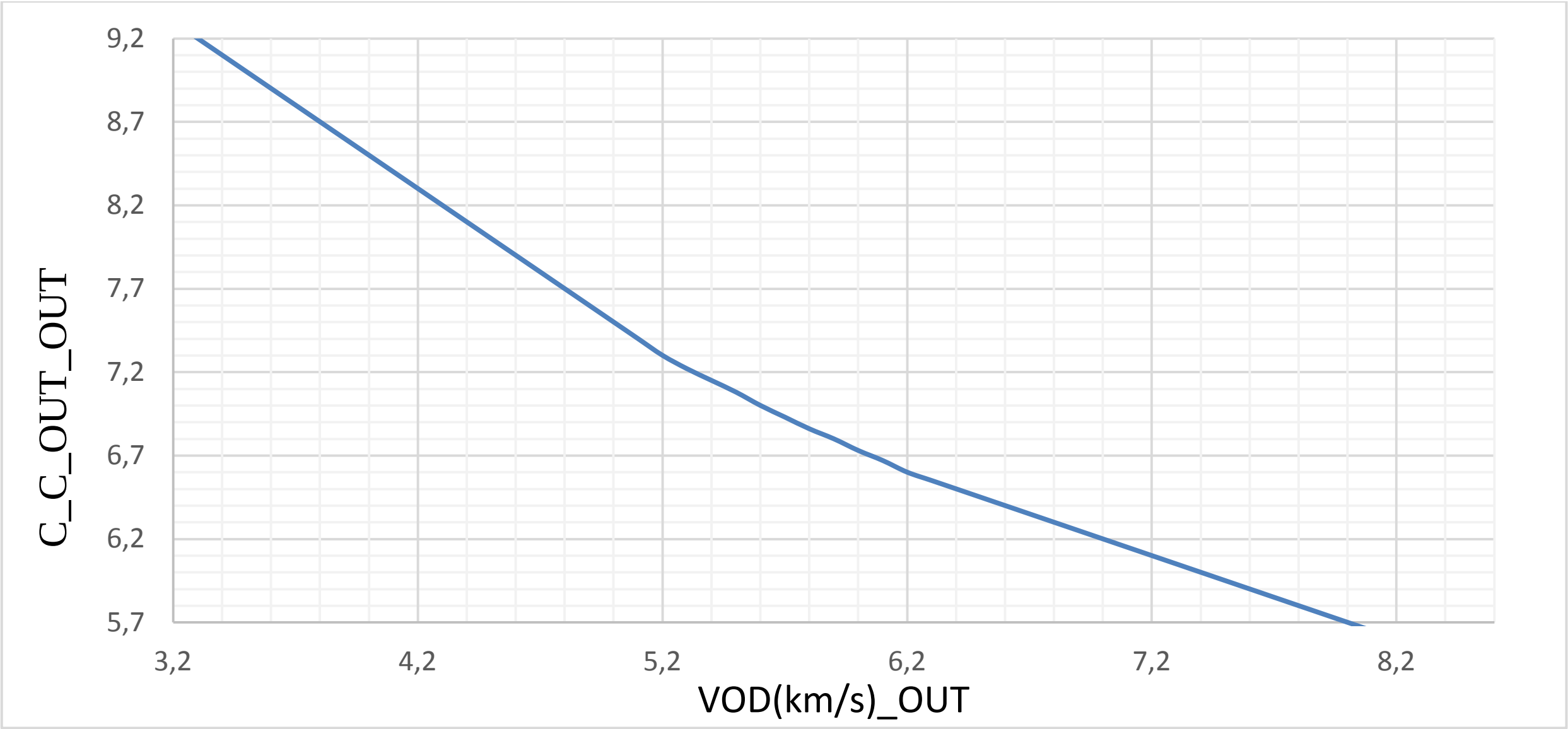

Figure 15: Plot showing C_C bond order decreasing with increasing VOD]

## Chemical Validity Discussion

It must be emphasized that the current solution of the inverse problem — predicting only two structural descriptors (C_C and O_O) — serves as a proof-of-concept demonstration. While these descriptors provide valuable directional guidance for molecular modification, they do not alone guarantee the existence of a chemically stable and synthetically accessible molecule. A practicing synthetic chemist would rightly question whether the predicted combination of bond orders corresponds to a real, valence-satisfied molecular structure. To address this, future work will integrate the NNSA-based inverse predictions with generative molecular models, such as variational autoencoders (VAEs) or graph neural networks (GNNs), trained to produce valid SMILES strings or molecular graphs that simultaneously match the target descriptor values and satisfy fundamental chemical constraints (e.g., valence rules, ring stability, and steric feasibility). This two-stage approach — property prediction followed by structure generation — will transform the current "property-to-descriptor" framework into a fully fledged "property-to-molecule" design tool.

## General Conclusions to Section 3

The results presented in Section 3 demonstrate the feasibility and effectiveness of the proposed approach for constructing NN‑MCMs of detonation using experimental data and quantum‑chemical calculations.

1. The effectiveness of the NNSA method has been demonstrated: a two‑order‑of‑magnitude reduction in MSE from NN1 to NN2 in the direct problem serves as strong quantitative evidence of the method’s ability to mitigate random errors in experimental data and to reveal highly smooth functional dependencies.

Critically, the performance on the test dataset indicates the generalization capability of the NNSA method.

2. Practical tools have been developed: neural network “calculators” have been created for both direct calculation of VOD from molecular structure and inverse design of molecular fragments. This shifts the focus of research from purely theoretical analysis toward applied use.

3. Interpretability of the NNSA results is ensured: analysis of the VOD dependence plots on various factors allows the influence of different molecular descriptors on detonation velocity to be identified.

4. Perspectives for virtual design are presented: the solution of the inverse problem serves as a proof of concept for the “property‑to‑structure” strategy.

Limitations and Future Work

The current study has several limitations.

First, the inverse problem solution presented in this work is currently limited to two structural descriptors (C_C and O_O). A more complete inverse model will be able to predict a larger number of molecular descriptors.

Second, the models presented in this work are not aimed at modeling sensitivity or other safety parameters, which are important for practical applications. In the future, we plan to carry out work in this direction.

## 4. Conclusion

Multifactor computational models based on effortless feed-forward neural networks with a new set of various quantum‑chemical descriptors have been developed for calculating and predicting the detonation velocity of HEMs and for solving inverse problems of HEM molecular structure design. The method of neural network successive approximations has presented and it’s effectiveness, allowing a significant increase in calculation and prediction accuracy while maintaining generalization capability is shown. The obtained results open up possibilities for the virtual design of new high‑energy materials with desired properties.